\documentclass[final,3p,times,twocolumn]{elsarticle}

\usepackage{amssymb}
\usepackage{amsmath}

\journal{Journal of Subatomic Particles and Cosmology}

\begin{document}

\AddToHookNext{shipout/foreground}{%
  \put(\dimexpr\paperwidth-25mm\relax,-22mm){%
    \makebox[0pt][r]{\normalfont\normalsize YITP-26-202, J-PARC-TH-0346}%
  }%
}

\begin{frontmatter}



\title{Lee-Yang zeros and edge singularity in an effective model of QCD}

\author[yitp,kek]{Masakiyo Kitazawa} \ead{kitazawa@yukawa.kyoto-u.ac.jp}

\author[kyoto]{Takahiro M. Doi} \ead{doi.takahiro.5d@kyoto-u.ac.jp}

\author[uwr,wigner]{Győző Kovács}
\ead{gyozo.kovacs@uwr.edu.pl}

\author[yitp]{Tatsuya Wada}
\ead{tatsuya.wada@yukawa.kyoto-u.ac.jp}

\affiliation[yitp]{
    organization={Yukawa Institute for Theoretical Physics, Kyoto University},
    city={Kyoto},
    postcode={606-8502},
    country={Japan}}

\affiliation[kek]{
    organization={J-PARC Branch, KEK Theory Center, Institute of Particle and Nuclear Studies, KEK},
    city={Tokai},
    postcode={319-1106},
    state={Ibaraki},
    country={Japan}}

\affiliation[kyoto]{
    organization={Division of Physics and Astronomy, Graduate School of Science, Kyoto University},
    addressline={Kitashirakawaoiwake, Sakyo},
    city={Kyoto},
    postcode={606-8502},
    country={Japan}}

\affiliation[uwr]{
    organization={Institute of Theoretical Physics, University of Wroc\l{}aw},
    addressline={plac Maksa Borna 9},
    city={Wroc\l{}aw},
    postcode={PL-50204},
    country={Poland}}

\affiliation[wigner]{
    organization={Institute for Particle and Nuclear Physics, HUN-REN Wigner Research Centre for Physics},
    addressline={Konkoly--Thege Miklós út 29--33},
    city={Budapest},
    postcode={1121},
    country={Hungary}}

\begin{abstract}
We investigate the distribution of Lee-Yang zeros in the complex chemical potential plane and their relation to the Lee-Yang edge singularity in a linear sigma model as an effective model of QCD. To treat finite-size systems in a mean-field approach, we define the partition function as an integral over the uniform mode of the order parameter, which allows a simultaneous treatment of Lee-Yang zeros in finite volume and the Lee-Yang edge singularity in the thermodynamic limit. We study the temperature dependence of the Lee-Yang zeros and demonstrate their behavior, especially near the critical point and vanishing chemical potential. We discuss the implications of our results for recent lattice QCD studies.
\end{abstract}




\end{frontmatter}



\section{Introduction}
\label{sec:intro}

Critical phenomena associated with phase transitions are of fundamental interest in a wide range of physical systems, including quantum chromodynamics (QCD). The identification of a second-order critical point (CP), however, becomes nontrivial when the system size is finite. In the thermodynamic limit, the CP is characterized by the divergence of susceptibilities governed by universal critical exponents. In contrast, in finite volume these divergences are smeared, and thermodynamic observables remain analytic even at the critical parameters of the infinite-volume system~\cite{Cardy:1988ag}. 

An interesting feature of finite-volume systems is that the partition function has discrete zeros in the complex parameter plane, known as the Lee-Yang zeros (LYZs). Their distribution encodes information on the nature and location of phase transitions~\cite{Wada:2024qsk}. In the thermodynamic limit, the LYZs accumulate along a line whose endpoint, known as the Lee-Yang edge singularity (LYES)~\cite{Fisher:1978pf}, reaches the real axis at the CP. Recently, the LYES has been actively exploited in lattice QCD studies to search for the QCD CP at nonzero baryon chemical potential $\mu_{\rm B}$ by treating the first LYZ as an approximation to the LYES~\cite{Bollweg:2022rps,Basar:2023nkp,Clarke:2024ugt,Adam:2025phc}. On the other hand, understanding the behavior of LYZs in the vicinity of the CP requires a theoretical description based on finite-size scaling (FSS)~\cite{Itzykson:1983gb}. In Refs.~\cite{Wada:2024qsk,Wada:2025ycz,Wada:2026tsk}, a novel method for locating the CP using ratios of LYZs, referred to as the Lee-Yang zero ratio (LYZR) method, was proposed based on the FSS properties of LYZs.

Effective models of QCD offer a useful framework for investigating the behavior of LYZs, provided that finite-size effects are properly taken into account. In the conventional treatment of finite-size effects in mean-field models~\cite{Kovacs:2023kbv}, the discretization of momenta due to the boundary conditions is incorporated into the effective potential, which is then minimized with respect to a spatially uniform order parameter. This procedure, however, leads to singularities of the free-energy density even in finite volume. It cannot describe LYZs, which arise from cancellations among contributions from different field configurations.

A minimal extension of the mean-field approximation that overcomes these difficulties was recently proposed in Ref.~\cite{Kovacs:2025gct}. In this approach, fluctuations of the order parameter are incorporated by integrating over its spatially uniform mode in the partition function. This procedure restores analyticity in finite volume, while recovering the conventional mean-field approximation in the thermodynamic limit. Applied to the quark-meson model at nonzero temperature $T$ and $\mu_{\rm B}$, this approach was shown to yield smooth susceptibilities across the first-order phase transition line and to reproduce FSS near the CP with mean-field critical exponents~\cite{Kovacs:2025gct}.

In this contribution, we employ this framework in the quark-meson model to investigate the LYZs in the complex $\mu_{\rm B}$ plane~\cite{Wada:2026qzt}. We discuss the system-size dependence of the first LYZ and its approach to the LYES, as well as the implications of our results for lattice QCD studies. We also apply the LYZR method and the single-LYZ method~\cite{Wada:2025ycz} and demonstrate that both methods successfully locate the CP in this model.

\section{Formalism}
\label{sec:formalism}

Let us consider a thermal system described by a real scalar order-parameter field $\phi(x)$ with an effective Euclidean action $S_{\rm E}(\phi)$. In the conventional mean-field approximation, one assumes a spacetime-independent field $\phi(x)=\bar\phi$ and introduces the effective potential $\mathcal{U}(\bar\phi)=(T/V)S_{\rm E}(\bar\phi)$, where $T$ and $V$ are the temperature and volume of the system, respectively. The free-energy density is then given by the minimum of $\mathcal{U}(\bar\phi)$. This minimization procedure, however, leads to nonanalytic behavior of the free energy even at finite volume.
To avoid this problem, we retain fluctuations of the uniform mode $\bar\phi$ and evaluate the partition function as~\cite{Kovacs:2025gct}
\begin{align}
    \mathcal{Z} = \int d\bar\phi\, e^{-V\mathcal{U}(\bar\phi)/T} \,.
    \label{eq:ZMF}
\end{align}
The free-energy density is then given by $f=-(T/V)\ln\mathcal{Z}$. At finite $V$, Eq.~\eqref{eq:ZMF} preserves analyticity provided that $\mathcal{U}(\bar\phi)$ is analytic. In the thermodynamic limit, the integral is dominated by the global minimum of $\mathcal{U}(\bar\phi)$, and the conventional mean-field results are recovered.

\begin{figure}[t]
\centering
\includegraphics[width=0.95\linewidth]{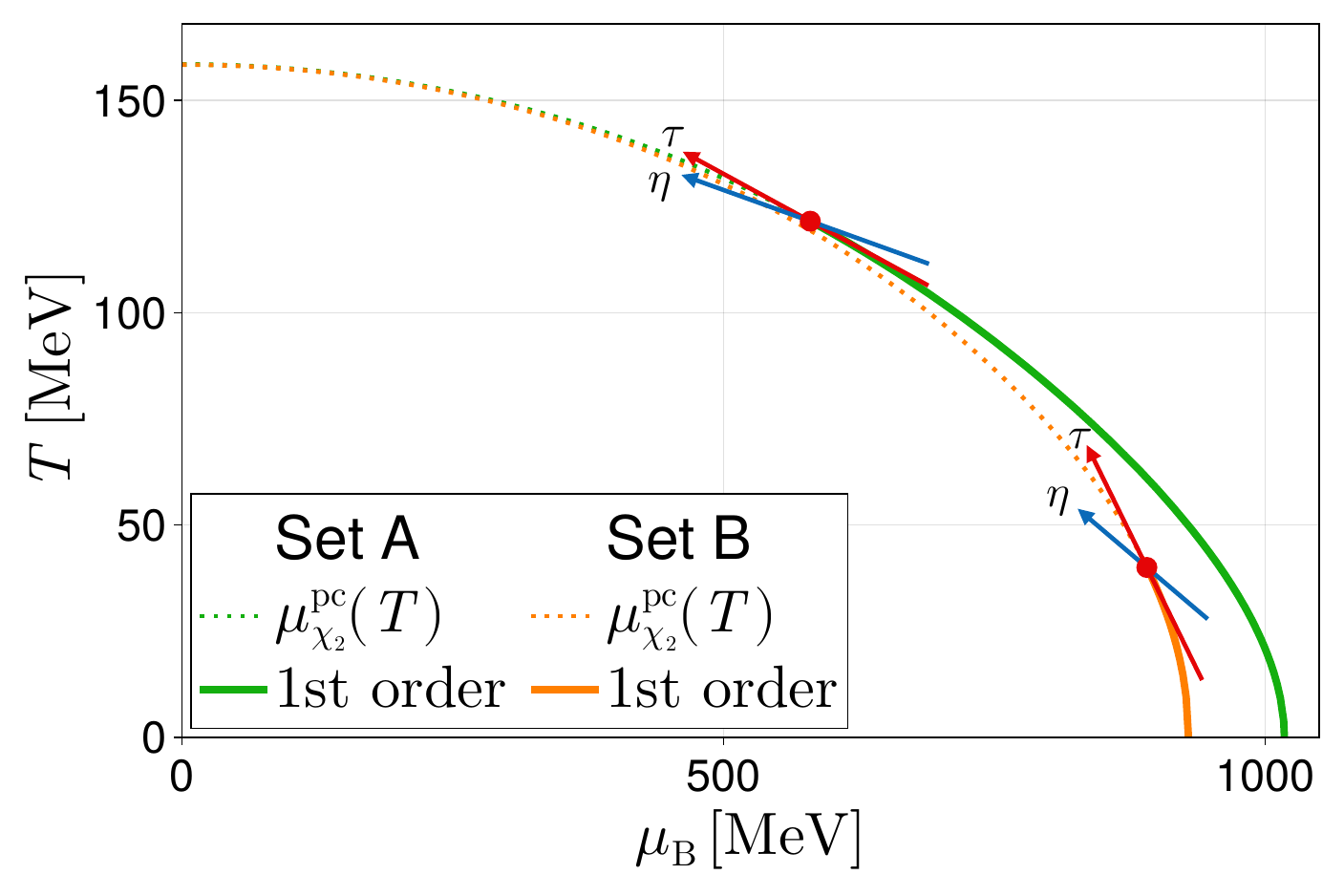}
\caption{Phase diagram of the quark-meson model for parameter sets A and B~\cite{Wada:2026qzt}. The solid and dotted lines represent the first-order transition line and the pseudocritical line determined from the peak of the baryon number susceptibility $\chi_2$, respectively. The circles denote the CPs, and the arrows indicate the directions of the Ising axes.
}
\label{fig:phase_diag}
\end{figure}

We apply this framework to the single-component quark-meson model~\cite{Kovacs:2025gct,Wada:2026qzt}. Integrating out the quark fields in the presence of a uniform mesonic field $\bar\phi$, we obtain the effective potential
\begin{align}
    &\mathcal{U}(\bar\phi;T,\mu_{\rm B})
    = \frac{m^2}{2}\bar\phi^2
    + \frac{\lambda}{4}\bar\phi^4-h\bar\phi
    \notag\\    &\qquad 
    -2N_{\rm c}T\int\frac{d^3p}{(2\pi)^3}
    \sum_{\pm}\ln\left[1+e^{-(E(p)\mp\mu_q)/T}\right] \,,
    \label{eq:Ueff}
\end{align}
where $E(p)=\sqrt{p^2+g^2\bar\phi^2}$, $\mu_q=\mu_{\rm B}/3$, and $N_{\rm c}=3$. Here, the vacuum contribution from quarks is assumed to be absorbed into the parameters of the classical potential. We neglect the discretization of quark momenta at finite volume, so that the system-size dependence enters only through Eq.~\eqref{eq:ZMF}.
We fix $m^2=-0.155~\mathrm{GeV}^2$ and $h=0.0018~\mathrm{GeV}^3$ and employ two parameter sets, $(\lambda,g)=(29.0,4.55)$ (set A) and $(46.0,4.35)$ (set B). The resulting phase diagrams in the thermodynamic limit are shown in Fig.~\ref{fig:phase_diag}.

We define the LYZs $\mu_{\rm LY}^{(n)}(T,L)$ as the zeros of the partition function~\eqref{eq:ZMF} in the complex $\mu_{\rm B}$ plane at fixed $T$ and $L=V^{1/3}$, i.e.,
$\mathcal{Z}\big(T,\mu_{\rm LY}^{(n)}(T,L),L\big)=0$,
where $n$ labels the LYZs in the upper-half plane in order of increasing imaginary part.
For $T>T_{\rm CP}$, the LYZs approach the LYES, $\mu_{\rm ES}(T)$, in the thermodynamic limit. The LYES corresponds to the coalescence of two saddle points of $\mathcal{U}$ and is determined by solving $\partial\mathcal{U}/\partial\bar\phi=\partial^2\mathcal{U}/\partial\bar\phi^2=0$ for complex $\bar\phi$ and $\mu_{\rm B}$ at fixed $T$.

\begin{figure*}[t]
\centering
\includegraphics[width=0.48\linewidth]{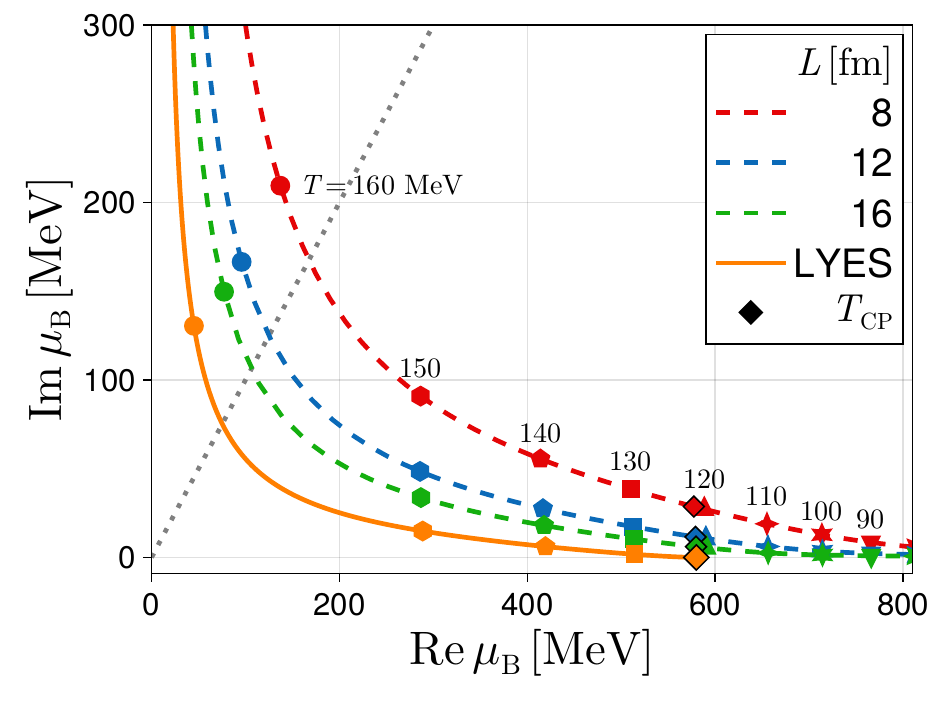}
\includegraphics[width=0.48\linewidth]{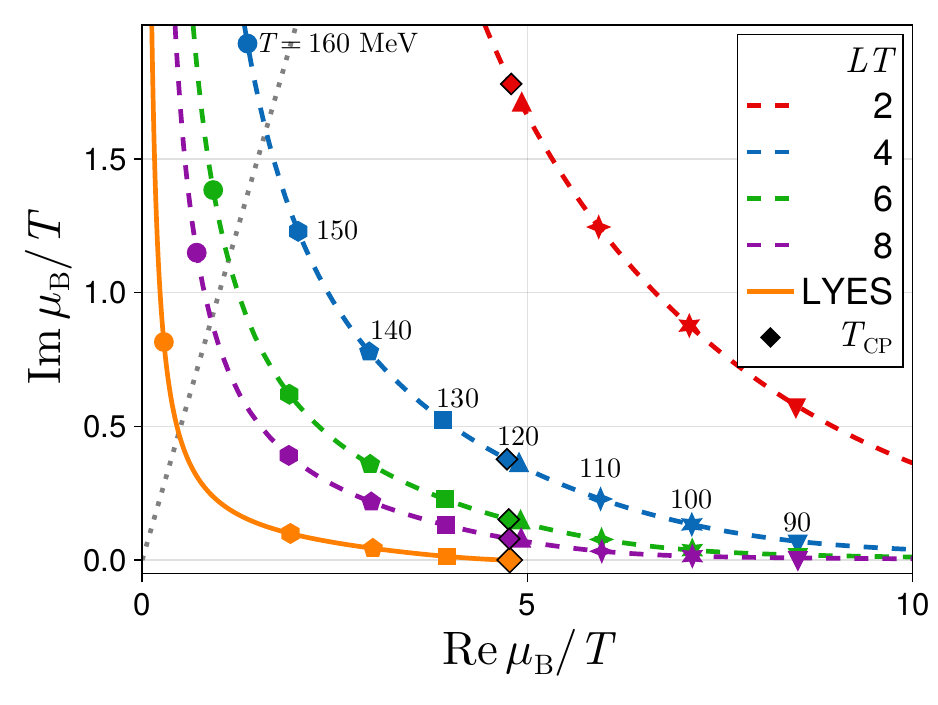}
\caption{Trajectories of the first LYZ (dashed lines) and the LYES (solid line) for parameter set A in the complex $\mu_{\rm B}$ plane at fixed $L=8,\,12,\,16~\mathrm{fm}$ (left) and in the complex $\mu_{\rm B}/T$ plane at fixed $LT=2,\,4,\,6,\,8$ (right). Different markers indicate the locations at selected temperatures. The dotted lines represent $\mathrm{Im}\,\mu_{\rm B}=\mathrm{Re}\,\mu_{\rm B}$~\cite{Wada:2026qzt}.}
\label{fig:LYES_LYZ}
\end{figure*}

As a method to locate the CP from the behavior of LYZs, Refs.~\cite{Wada:2024qsk,Wada:2025ycz} introduced the LYZR
\begin{align}
    \mathcal{R}_{nm}(T,L)
    = \frac{\mathrm{Im}\,\mu_{\rm LY}^{(n)}(T,L)}
    {\mathrm{Im}\,\mu_{\rm LY}^{(m)}(T,L)} \,.
    \label{eq:LYZR}
\end{align}
In the vicinity of the CP, the FSS relation for the LYZR leads to 
\begin{align}
    \mathcal{R}_{nm}(T,L)
    = r_{nm} +C_{nm}(T-T_{\rm CP})L^{y_\tau}\,,
    \label{eq:LYZRscaling}
\end{align}
up to corrections to FSS, where $y_\tau=3/2$ in the present mean-field model. Equation~\eqref{eq:LYZRscaling} implies that $\mathcal{R}_{nm}(T,L)$ takes an $L$-independent universal value $\mathcal{R}_{nm}(T_{\rm CP},L)=r_{nm}$. The CP can thus be located from the intersection of $\mathcal{R}_{nm}(T,L)$ for different $L$.

A similar analysis can be performed using only the first LYZ~\cite{Wada:2025ycz}. Since $\mathrm{Im}\,\mu_{\rm LY}^{(1)}$ scales as $L^{-y_\eta}$ at the CP, the rescaled LYZ $L^{y_\eta}\mathrm{Im}\,\mu_{\rm LY}^{(1)}$ for different $L$ also intersect at $T=T_{\rm CP}$ to leading order in FSS. This single-LYZ method requires prior knowledge of $y_\eta$, which is $9/4$ in the present model.

\section{Results}
\label{sec:results}

In the left panel of Fig.~\ref{fig:LYES_LYZ}, we show the trajectories of the first LYZ and the LYES in the complex $\mu_{\rm B}$ plane as $T$ is varied for parameter set A. As $L$ increases, the first LYZ approaches the LYES for $T>T_{\rm CP}$ and the real axis for $T\leq T_{\rm CP}$. We also find that the real part of the first LYZ is almost insensitive to $L$ near the CP, whereas its imaginary part exhibits a pronounced system-size dependence.
For comparison with lattice QCD simulations, the right panel of Fig.~\ref{fig:LYES_LYZ} shows the corresponding trajectories in the complex $\mu_{\rm B}/T$ plane at fixed aspect ratios $LT$. A sizable deviation of the first LYZ from the LYES is observed even at $LT=8$ and becomes more pronounced for smaller $LT$. In particular, while $\mathrm{Im}\,\mu_{\rm ES}$ vanishes at $T=T_{\rm CP}$, $\mathrm{Im}\,\mu_{\rm LY}^{(1)}$ remains nonzero at finite volume. This result suggests that care must be taken when identifying the first LYZ with the LYES in lattice QCD analyses. Such an identification may lead to an underestimation of $T_{\rm CP}$ when the imaginary part of the first LYZ is extrapolated to zero.

\begin{figure*}[t]
\centering
\includegraphics[width=0.48\linewidth]{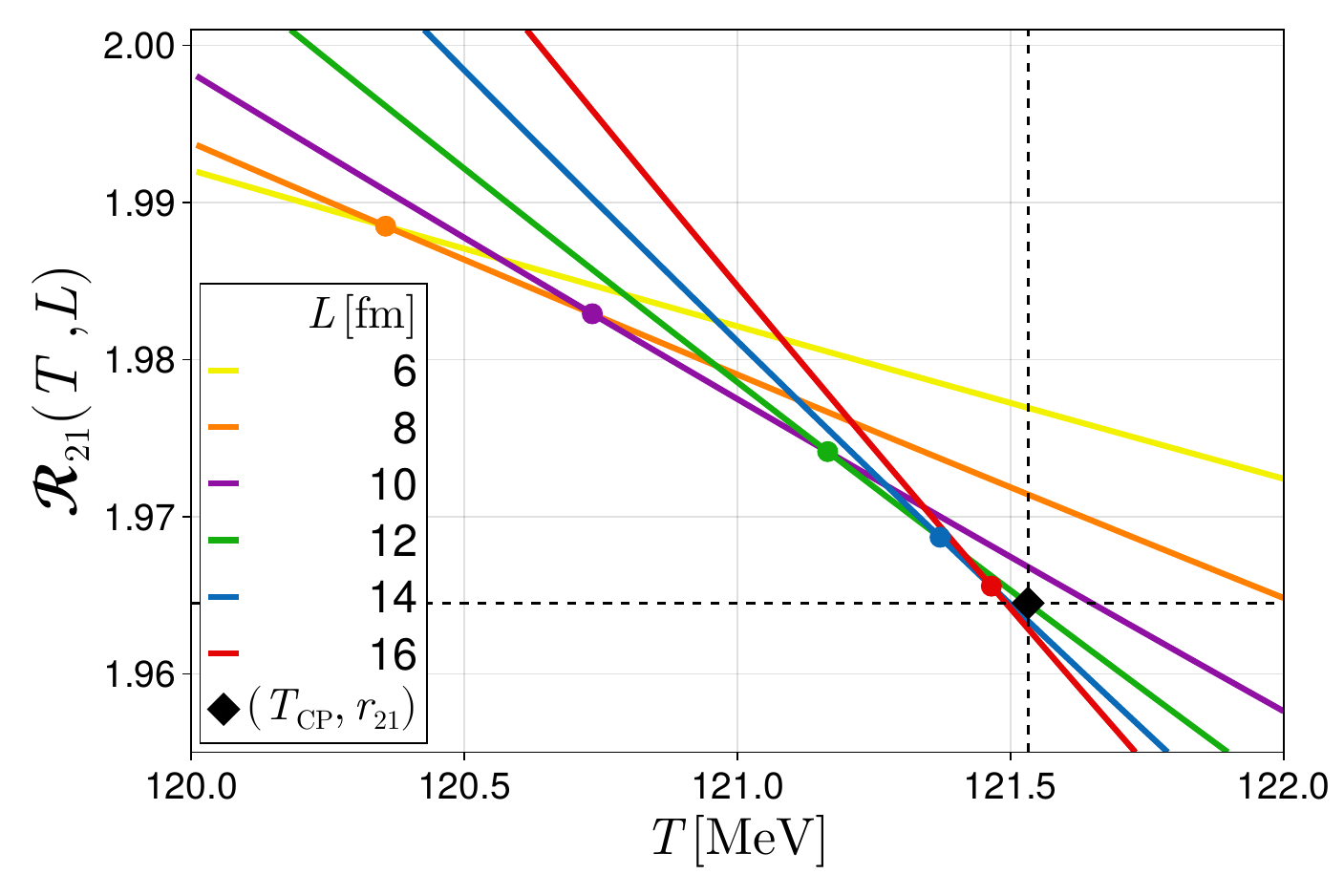}
\includegraphics[width=0.48\linewidth]{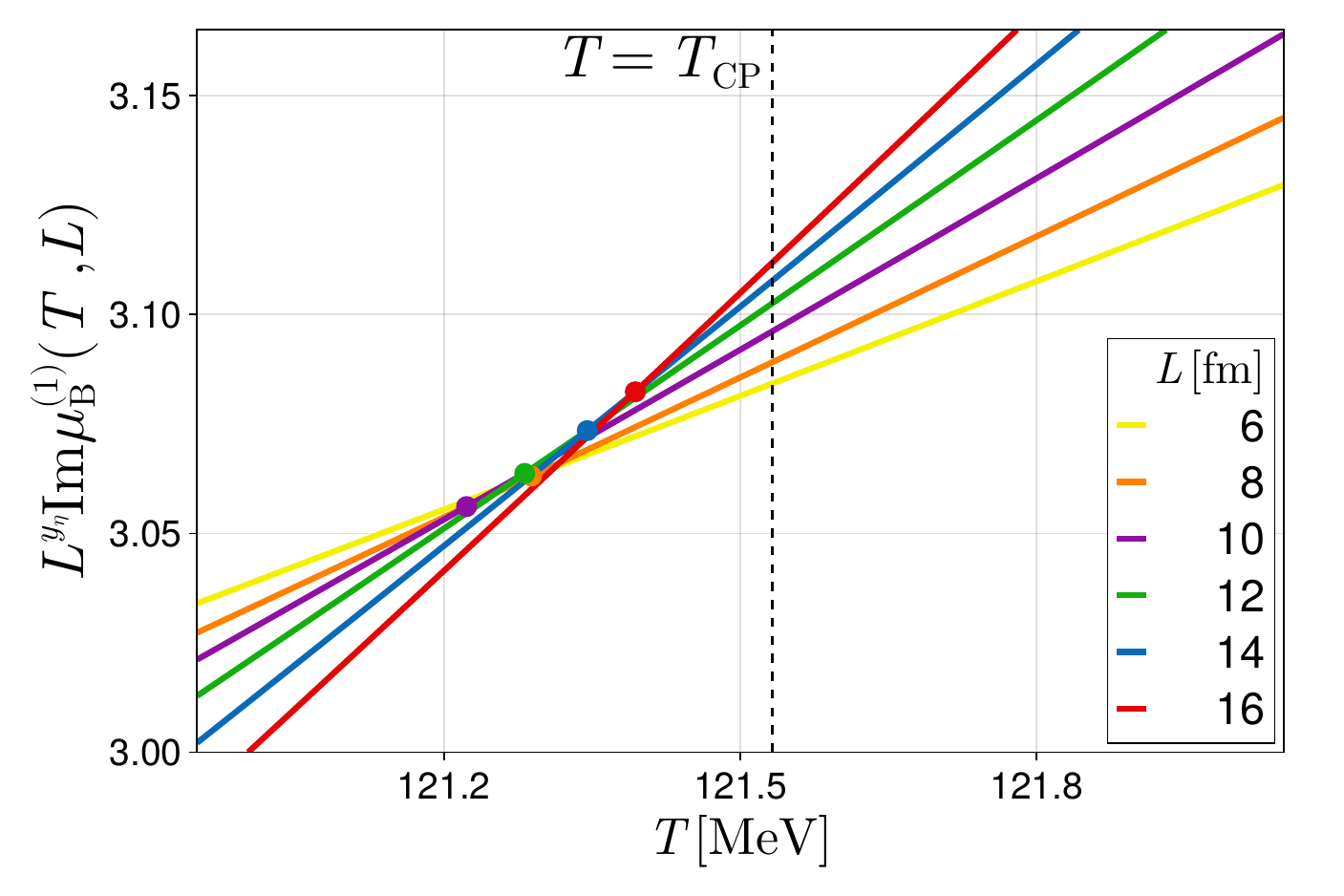}
\caption{Temperature dependence of the LYZR $\mathcal{R}_{21}(T,L)$ (left) and the rescaled imaginary part of the first LYZ, $L^{y_\eta}\mathrm{Im}\,\mu_{\rm LY}^{(1)}(T,L)$ (right), for $L=6,\,8,\,10,\,12,\,14,$ and $16~\mathrm{fm}$ with parameter set A. In the left panel, the markers denote intersections of curves for adjacent system sizes, with their colors corresponding to the larger system size in each pair. The vertical and horizontal dashed lines indicate $T_{\rm CP}$ and $r_{21}$, respectively~\cite{Wada:2026qzt}.}
\label{fig:LYZR}
\end{figure*}

Next, we apply the LYZR and single-LYZ methods discussed in Sec.~\ref{sec:formalism} to locate the CP. In the left panel of Fig.~\ref{fig:LYZR}, we show the $T$ dependence of $\mathcal{R}_{21}(T,L)$ for various $L$. The intersection points for adjacent system sizes, indicated by the circles, approach $(T_{\rm CP},r_{21})$ with increasing $L$. The intersection temperatures agree with $T_{\rm CP}$ within $1\%$ for $L\geq8~\mathrm{fm}$ ($LT\gtrsim5$). The residual deviations of the intersection points from $(T_{\rm CP},r_{21})$ are attributed to corrections to FSS arising from irrelevant operators, which are investigated in detail in Ref.~\cite{Wada:2026qzt}.

The right panel of Fig.~\ref{fig:LYZR} shows the results of the single-LYZ method. The intersection temperatures of $L^{y_\eta}\mathrm{Im}\,\mu_{\rm LY}^{(1)}$ also converge toward $T_{\rm CP}$ with increasing $L$, demonstrating the effectiveness of this method. This result is particularly encouraging for lattice QCD simulations~\cite{Clarke:2024ugt,Adam:2025phc}, where a reliable determination of the second LYZ remains challenging.

\section{Summary}

In this contribution, we have investigated the finite-size behavior of LYZs in the quark-meson model by incorporating fluctuations of the uniform mode of the order parameter into the mean-field approximation~\cite{Wada:2026qzt}. This framework allows us to study the LYZs in finite volume and the LYES in the thermodynamic limit on an equal footing.

We have shown that the first LYZ exhibits a sizable deviation from the LYES even at $LT=8$. This finding suggests that identifying the first LYZ with the LYES in lattice QCD simulations may introduce a significant systematic uncertainty in the determination of the QCD CP. We have also demonstrated that both the LYZR and single-LYZ methods successfully locate the CP in our model by exploiting the FSS properties of LYZs. These results highlight the importance of a systematic study of the volume dependence of LYZs in lattice QCD simulations for a reliable determination of the location of the QCD CP.

\bibliographystyle{elsarticle-num}
\bibliography{biblio}



\end{document}